\documentclass[%
 reprint,
 amsmath,amssymb,
 aps,
floatfix,
]{revtex4-2}
\usepackage[most]{tcolorbox}
\usepackage{graphicx}
\usepackage{dcolumn}
\usepackage{bm}
\usepackage{hyperref}
\usepackage{slashed}
\usepackage{float}
\usepackage{etoolbox}
\makeatletter
\patchcmd{\@makecaption}{\small\rmfamily}{\fontsize{7.6}{8.6}\selectfont\rmfamily}{}{}
\makeatother
\usepackage{orcidlink}
\usepackage{geometry}
\usepackage{mathrsfs}
\definecolor{revUnified}{RGB}{190,30,45}
\definecolor{acsblue}{RGB}{0,102,153}
\hypersetup{
    pdftitle={A spin-dependent stable branch of zero-energy charged-particle orbits in the Kerr--Wald field},
    pdfauthor={Abdullah Guvendi et al},
    pdfsubject={Spin-dependent stability of zero-energy charged-particle circular orbits in the Kerr--Wald field},
    pdfkeywords={Kerr black hole, Wald field, charged particle, zero canonical energy, epicyclic stability},
    colorlinks=true,
    linkcolor=red,
    citecolor=blue,
    urlcolor=acsblue,
    breaklinks=true,
    pdfstartview=FitH
}
\newcommand{\dd}{\mathrm{d}}
\newcommand{\Rcal}{\mathcal{R}}
\newcommand{\be}{\beta}

\AtBeginEnvironment{tabular}{\fontsize{7.6}{8.6}\selectfont}
\AtBeginEnvironment{tabular*}{\fontsize{7.6}{8.6}\selectfont}
\AtBeginEnvironment{thebibliography}{\fontsize{7.6}{8.6}\selectfont\linespread{1.4}\selectfont}

\newcommand{\Einf}{\mathscr E_{\infty}}
\begin{document}
\fontsize{7.6}{8.6}\selectfont 
\title{A spin-dependent stable branch of zero-energy charged-particle orbits in the Kerr--Wald field}

\author{Abdullah Guvendi\orcidlink{0000-0003-0564-9899}}
\email{abdullah.guvendi@erzurum.edu.tr}
\affiliation{Department of Basic Sciences, Erzurum Technical University, 25050 Erzurum, T\"urkiye}

\author{João V. R. Alencar\orcidlink{0009-0008-3042-5807}}
\email{joaoalencar@alu.ufc.br (Corresponding Author)}
\affiliation{Department of Teleinformatics Engineering, Federal University of Cear\'{a} (UFC), Fortaleza, CE, 60440-900, Brazil}

\author{Feyzollah Younesizadeh\orcidlink{0000-0003-2615-4406}}
\email{fyounesizadeh@aut.ac.ir}
\affiliation{Department of Physics, Amirkabir University of Technology (Tehran Polytechnic), P.O.Box: 15875-4413, Tehran, Iran}

\author{Younes Younesizadeh\orcidlink{0000-0003-1884-4060}}
\email{younesizadeh@cfu.ac.ir}
\affiliation{Department of Physics, Amirkabir University of Technology (Tehran Polytechnic), P.O.Box: 15875-4413, Tehran, Iran}

\begin{abstract}
\fontsize{7.6}{8.6}\selectfont \setlength{\parindent}{0pt}
We investigate equatorial circular motion of a charged massive test particle in the Wald electromagnetic field of a Kerr black hole, selecting orbits by vanishing asymptotically normalized canonical Killing energy. The normalization is expressed through the residual-gauge-invariant combination $\Einf=E+qA_t(\infty)$, which equals $E$ in the gauge $A_t(\infty)=0$. The exact equatorial mass-shell constraint yields a radial first integral whose circularity conditions reduce, at fixed spin, to an algebraic solution locus parametrized by radius. Radial stability follows from the second derivative of this exact radial function, whereas vertical stability is obtained independently from the Hessian of the complete off-equatorial Hamiltonian. For $a/M=0.9$, the positive-coupling branch contains a finite segment stable against both perturbation modes, bounded by distinct radial and vertical marginal orbits. We extend the continuation to eight spins, $0.1\leq a/M\leq0.99$, and find that the inner radial marginal radius moves from $2.1346M$ to $1.3657M$, while the outer vertical marginal radius moves from $3.0000M$ to $3.1744M$. {For each of the eight sampled spins, the continued branch contains one simultaneously stable interval, and all eight intervals include $r=5M/2$.} Direct integration of the reduced Hamilton equations reproduces both analytical proper-time epicyclic frequencies with relative differences below $10^{-5}$. The inner radial boundary crosses the equatorial static limit at $a_{\rm c}/M=0.74564939$. These results establish the spin dependence of the zero-normalized-energy circular-orbit sector and its radial and vertical stability.
\end{abstract}
\keywords{Kerr black hole, Wald electromagnetic field, charged-particle motion, circular orbits, epicyclic stability}
\maketitle
\setlength{\parindent}{0pt}

\section{Introduction}\label{sec:introduction}

Charged-particle motion around a rotating black hole is governed by the interplay between spacetime curvature, frame dragging, and the electromagnetic Lorentz force. A standard analytic model is the test field generated when a Kerr black hole is immersed in an asymptotically uniform magnetic field aligned with its rotation axis; this is the Wald solution \cite{Wald1974}. The Kerr geometry and its global properties were established in Refs.~\cite{Kerr1963} and \cite{BoyerLindquist1967}. Carter's analysis exposed the separability structure underlying geodesic and charged-particle motion in Kerr-type geometries \cite{Carter1968}. The circular-orbit structure and the role of locally nonrotating frames in Kerr spacetime were developed in a classic treatment by Bardeen, Press, and Teukolsky \cite{BardeenPressTeukolsky1972}.

The electromagnetic field around rotating black holes has been studied using several complementary approaches. Early analyses include the construction of stationary axisymmetric fields around Kerr black holes \cite{Petterson1975} and the magnetic-field solution associated with a current loop around a Schwarzschild black hole \cite{Petterson1974}. Reviews of magnetized black-hole electrodynamics are available in Ref.~\cite{AlievGaltsov1989}. The effects of magnetic fluxes and external electromagnetic environments have also been examined in Ref.~\cite{BicakJanis1985} and in the study of a moving black hole in an asymptotically uniform field by Morozova, Rezzolla, and Ahmedov \cite{Morozova2014}. More recent work has clarified that the familiar Wald construction must be generalized when the background is nonvacuum or belongs to a modified-gravity theory \cite{AzregAinou2016}.

The dynamics of charged particles in these backgrounds has a substantial literature. Early investigations considered charged-particle trajectories in electromagnetic fields on Kerr spacetime \cite{PrasannaVishveshwara1978}, reviewed the general-relativistic framework \cite{Prasanna1980}, and analyzed the motion in locally nonrotating frames \cite{PrasannaChakraborty1980}. The influence of a uniform magnetic field on marginally stable circular motion was studied by Aliev and Özdemir \cite{AlievOzdemir2002}. Magnetized orbits in Kerr spacetime were considered by de Felice, Sorge, and Zilio \cite{deFelice2004}. Weak-field charged-particle dynamics was investigated by Frolov and Shoom \cite{FrolovShoom2010} and by Shiose, Kimura, and Chiba \cite{Shiose2014}. Related analyses include charged-particle motion around slowly rotating Kerr black holes \cite{Hussain2014}, rotating non-Kerr compact objects \cite{Abdujabbarov2013}, and quasi-Kerr geometries \cite{Narzilloev2019}. The integrability of charged-particle motion in Kerr--Newman spacetime provides a useful complementary comparison \cite{HackmannXu2013}.

The stability and non-equatorial dynamics of magnetized orbits have also received attention. Quasiharmonic oscillations of charged particles around magnetized Schwarzschild black holes were studied by Kološ, Stuchlík, and Tursunov \cite{Kolos2015}. Tursunov, Stuchlík, and Kološ derived analytical circular-orbit profiles and radial and vertical oscillation frequencies for weakly magnetized rotating black holes \cite{Tursunov2016}. Chaotic scattering and the loss of regular motion have been investigated in Refs.~\cite{StuchlikKolos2016} and \cite{Panis2019}. The role of magnetic fields in charged-particle dynamics has subsequently been explored for Kerr black holes with an inductive charge \cite{Sun2021}, in split-monopole magnetospheres \cite{KhanChen2023}, and in nonvacuum hairy black-hole geometries \cite{CaoWuLyu2024}. Recent work has also examined circular orbits in more general axisymmetric magnetic multipole fields \cite{Kerner2025}. Observationally oriented studies have considered polarized emission from charged-particle orbits \cite{Lee2023}. Studies of charged test particles in magnetized Schwarzschild backgrounds, including quantum-corrected geometries, provide further comparisons for the role of the background spacetime \cite{GaoDeng2021}. Finally, the distinction between test-particle dynamics and electromagnetic self-force effects is important when assessing the limitations of the present approximation \cite{TorresDolan2022}.

Building on the established framework for charged-particle circular motion and epicyclic stability in magnetized Kerr backgrounds, including the analysis of Ref.~\cite{Tursunov2016}, we focus on the sector selected by vanishing asymptotically normalized canonical Killing energy. This energy selection provides a precise way to characterize the circular solutions and their stability within the Kerr--Wald system. The canonical energy of a charged particle changes under a stationary constant gauge shift: if $A_t\mapsto A_t+C$, then $E\mapsto E-qC$. The combination
\begin{equation}
\Einf \equiv E+qA_t(\infty)
\label{eq:Einf}
\end{equation}
is invariant under this residual transformation. We therefore impose $\Einf=0$. In the gauge $A_t(\infty)=0$, this condition is simply $E=0$ and identifies the energy level relative to infinity on which the circular-orbit branch is constructed.

The present analysis selects a particular energy level within this established dynamics and determines its circular-orbit stability. Specifically, we derive an explicit algebraic parametrization of the positive-coupling, asymptotically normalized zero-energy branch for a benchmark spin and evaluate its radial and vertical stability independently. The vertical frequency is calculated independently from the Hessian of the full off-equatorial Hamiltonian. We then continue the circularity equations over a sequence of black-hole spins and determine the two marginal-stability boundaries and the coupling interval between them. This procedure separates the energy-selection condition from the local stability criteria and makes the role of spin quantitatively explicit.

After the motivation set out in Sec.~\ref{sec:introduction}, the paper is organized as follows. Section~\ref{sec:geometry} introduces the Kerr geometry, the Wald test field, the asymptotic energy normalization, and the equatorial radial first integral. Section~\ref{sec:branch-stability} derives the positive-coupling algebraic branch and obtains the radial and vertical epicyclic frequencies from independent perturbation calculations. Section~\ref{sec:spin-validation} presents the spin-dependent marginal boundaries, the transition across the equatorial static limit, and the direct Hamiltonian integration test. Section~\ref{sec:conclusions} summarizes the physical results and the approximations under which they hold.

\section{Kerr--Wald dynamics and normalized energy}\label{sec:geometry}

We use $G=c=1$ and metric signature $(-,+,+,+)$. In Boyer--Lindquist coordinates, the Kerr metric is written in the standard form of Refs.~\cite{Kerr1963} and \cite{BoyerLindquist1967}:
\begin{align}
\dd s^2={}&-\left(1-\frac{2Mr}{\Sigma}\right)\dd t^2
-\frac{4aMr\sin^2\theta}{\Sigma}\dd t\,\dd\phi \nonumber\\
&+\frac{\Sigma}{\Delta}\dd r^2+\Sigma\dd\theta^2
+\frac{\mathcal A\sin^2\theta}{\Sigma}\dd\phi^2,
\end{align}
where
\begin{equation}
\begin{aligned}
\Sigma&=r^2+a^2\cos^2\theta,\qquad
\Delta=r^2-2Mr+a^2,\\
\mathcal A&=(r^2+a^2)^2-a^2\Delta\sin^2\theta.
\end{aligned}
\end{equation}
The outer horizon is $r_+=M+\sqrt{M^2-a^2}$, with $|a|<M$.

The aligned Wald test field is constructed from the stationary and axial Killing vectors of Kerr spacetime \cite{Wald1974}; its covector potential is
\begin{equation}
A_\mu^{(W)}=\frac{B}{2}\left(\psi_\mu+2a\xi_\mu\right),
\label{eq:Wald}
\end{equation}
where $\xi^\mu=(\partial_t)^\mu$ and $\psi^\mu=(\partial_\phi)^\mu$. This representative has $A_t^{(W)}(\infty)=-aB$. The stationary gauge transformation generated by $\chi=aBt$ gives
\begin{equation}
A_\mu=A_\mu^{(W)}+\partial_\mu\chi,\qquad A_t(\infty)=0,
\end{equation}
without changing $F_{\mu\nu}$. Since $E_W=E+qaB$ and $A_t^{(W)}(\infty)=-aB$, Eq.~\eqref{eq:Einf} gives $\Einf=E_W-qaB=E$. Thus the condition used below is independent of a constant stationary gauge shift when expressed as $\Einf=0$.

The full potential in this normalized gauge is
\begin{equation}
\frac{A_t}{B}=\frac{aMr(1+\cos^2\theta)}{\Sigma},\qquad
\frac{A_\phi}{B}=\frac{\sin^2\theta}{2\Sigma}
\left(\mathcal A-4a^2Mr\right).
\label{eq:fullA}
\end{equation}
Stationarity and axisymmetry give conserved canonical momenta associated with the Killing fields, $P_t$ and $P_\phi$. For a particle of mass $m$ and charge $q$, the canonical four-momentum is $P_\mu=m u_\mu+qA_\mu$, and the conserved canonical energy and angular momentum are $E=-P_t$ and $L=P_\phi$, respectively. We use the corresponding specific momentum $p_\mu=P_\mu/m=u_\mu+(q/m)A_\mu$; hence $E/m=-p_t$ and $L/m=p_\phi$. These constants follow from the Noether symmetries associated with stationarity and axisymmetry \cite{Wald1984} and \cite{Tursunov2016}. We therefore define
\begin{equation}
\be=\frac{qB}{2m},\qquad \ell=\frac{L}{m},\qquad
\mathcal E=\frac{\Einf}{m}.
\end{equation}
At $\mathcal E=0$, the equatorial mechanical covariant components $u_\mu=p_\mu-(q/m)A_\mu$ are
\begin{equation}
u_t=-\frac{2\be aM}{r},\qquad
u_\phi=\ell-\be\left(r^2+a^2-\frac{2Ma^2}{r}\right).
\label{eq:mechanical}
\end{equation}
Introducing
\begin{equation}
X(r)=\ell-\be(r^2+a^2),
\end{equation}
the mass-shell condition $g^{\mu\nu}u_\mu u_\nu=-1$ gives the exact equatorial first integral
\begin{equation}
r^4\dot r^2=\Rcal(r)
=a^2(2\be Mr-X)^2-\Delta(r^2+X^2).
\label{eq:radial}
\end{equation}
No expansion in $\be$ is used. Differentiation at fixed $(\be,\ell)$ yields
\begin{align}
\Rcal'={}&4a^2\be(M+r)(2\be Mr-X)\nonumber\\
&-2(r-M)(r^2+X^2)-2\Delta r(1-2\be X).
\label{eq:Rprime}
\end{align}
An equatorial circular orbit therefore satisfies
\begin{equation}
\Rcal(r_0)=0,\qquad \Rcal'(r_0)=0.
\label{eq:circular}
\end{equation}

\section{Algebraic branch and independent stability conditions}\label{sec:branch-stability}

For the explicit benchmark $M=1$, $a=0.9$, eliminating $\ell$ from Eq.~\eqref{eq:circular} gives a quadratic equation for $z=\be^2$,
\begin{equation}
-324P_6(r)z^2+P_8(r)z+25D_-^2(r)=0,
\label{eq:resultant}
\end{equation}
where
\begin{align}
P_6(r)={}&10000r^6-60000r^5+128100r^4\\
&-96200r^3+13122r-1539,\nonumber\\
P_8(r)={}&1000000r^8-8000000r^7+24810000r^6\\
&-35240000r^5+19240000r^4+2932200r^3\nonumber\\
&-7136100r^2+3855600r-780759,\nonumber\\
D_\mp(r)={}&100r^3-400r^2+400r\mp81.
\end{align}
The positive-coupling root is
\begin{equation}
\be_+(r)=
\left[
\frac{P_8(r)+\sqrt{P_8^2(r)+32400P_6(r)D_-^2(r)}}
{648P_6(r)}
\right]^{1/2}.
\label{eq:betabranch}
\end{equation}
The angular momentum follows from
\begin{equation}
\ell_+(r)=
\frac{\be_+^2(r)A_5(r)+50D_-(r)}
{100\be_+(r)D_+(r)},
\label{eq:ellbranch}
\end{equation}
with
\begin{equation}
\begin{aligned}
A_5(r)={}&10000r^5-40000r^4+48100r^3\\
&-40500r^2+64800r+22761.
\end{aligned}
\end{equation}
The reconstructed expressions are substituted into both original circularity equations. This back-substitution verifies directly that the displayed branch solves the original circularity system and removes any extraneous candidates introduced by algebraic elimination.

The algebraic locus specifies circular solutions, but it does not by itself determine whether those solutions are dynamically stable. We therefore perturb the exact radial first integral while holding the particle and field parameters fixed. For radial perturbations, expansion of Eq.~\eqref{eq:radial} about a circular orbit gives \cite{guvendi2026}
\begin{equation}
\delta\ddot r+\omega_{r,\tau}^2\delta r=0,\qquad
\omega_{r,\tau}^2=-\frac{\Rcal''(r_0)}{2r_0^4},
\label{eq:wr}
\end{equation}
where the derivative is taken at fixed $(\be,\ell)$. For reproducibility, writing $Y=2\be r-X$ for $M=1$, one obtains
\begin{align}
\Rcal''={}&2a^2\left[(Y')^2+YY''\right]
-\Delta''(r^2+X^2)-2\Delta'(2r+2XX')\nonumber\\
&-\Delta\left[2+2(X')^2+2XX''\right],
\end{align}
with $X'=-2\be r$, $X''=-2\be$, $Y'=2\be(1+r)$, and $Y''=2\be$.

Radial stability does not determine stability against displacement away from the equatorial plane. The vertical mode must instead be calculated from the full two-dimensional reduced dynamics. We write the reduced mass-shell Hamiltonian in terms of the canonical radial and polar momenta and the mechanical Killing components $\pi_t=p_t-(q/m)A_t$ and $\pi_\phi=p_\phi-(q/m)A_\phi$:
\begin{equation}
H=\frac{1}{2\Sigma}\left[
\Delta p_r^2+p_\theta^2-\frac{\mathcal P^2}{\Delta}+\mathcal W^2
\right],
\label{eq:H}
\end{equation}
where, at $\mathcal E=0$,
\begin{align}
\pi_t&=p_t-\frac{q}{m}A_t=-\frac{q}{m}A_t,\qquad
\pi_\phi=\ell-\frac{q}{m}A_\phi,\nonumber\\
\mathcal P&=(r^2+a^2)\pi_t+a\pi_\phi,\qquad
\mathcal W=a\sin\theta\,\pi_t+\frac{\pi_\phi}{\sin\theta}.
\end{align}
The Hamiltonian satisfies $H=-1/2$ on the unit-mass shell. Reflection symmetry gives $H_{,\theta}=0$ at $\theta=\pi/2$. Linearization at fixed canonical $(E,L)$ yields
\begin{equation}
\omega_{\theta,\tau}^2=
\frac{1}{\Sigma_0}H_{,\theta\theta}
\bigg|_{p_r=p_\theta=0,\,\theta=\pi/2}.
\label{eq:wtheta}
\end{equation}
For $M=1$, direct differentiation of the full off-equatorial Hamiltonian gives
\begin{equation}
\omega_{\theta,\tau}^2=-\frac{\mathcal N_\theta}{r^5\Delta},
\label{eq:wthetaexplicit}
\end{equation}
where
\begin{align}
\mathcal N_\theta={}&-6a^6\be^2+a^4\be^2r^3-10a^4\be^2r^2
-4a^4\be^2r+8a^4\be\ell\nonumber\\
&+2a^2\be^2r^5-6a^2\be^2r^4+8a^2\be^2r^3
-2a^2\ell^2\nonumber\\
&+\be^2r^7-2\be^2r^6-\ell^2r^3+2\ell^2r^2.
\label{eq:Ntheta}
\end{align}
The mixed radial--vertical Hessian vanishes on the equatorial plane by reflection symmetry. Consequently, the linearized radial and vertical modes decouple at an equatorial circular orbit. Simultaneous linear stability therefore requires both $\omega_{r,\tau}^2>0$ and $\omega_{\theta,\tau}^2>0$.

For $a/M=0.9$, the two marginal conditions occur at
\begin{equation}
r_{\rm ms}^{(r)}/M=1.7648919495,\qquad
r_{\rm ms}^{(\theta)}/M=3.1205957365.
\label{eq:marginal09}
\end{equation}
The simultaneously stable interval is the open interval between these radii. Along it, the coupling increases monotonically from $\be M=0.5077453856$ to $\be M=1.0765392921$. A fixed particle in a fixed field has fixed $\be$; its stable circular orbit is obtained by intersecting this locus with the corresponding constant-$\be$ section. For example, $\be M=0.8$ selects
\begin{equation}
r/M=2.6133374153,\qquad \ell/M=5.7362294786.
\label{eq:benchmark-orbit}
\end{equation}

\begin{figure}[tbp]
\centering
\includegraphics[width=0.8\columnwidth]{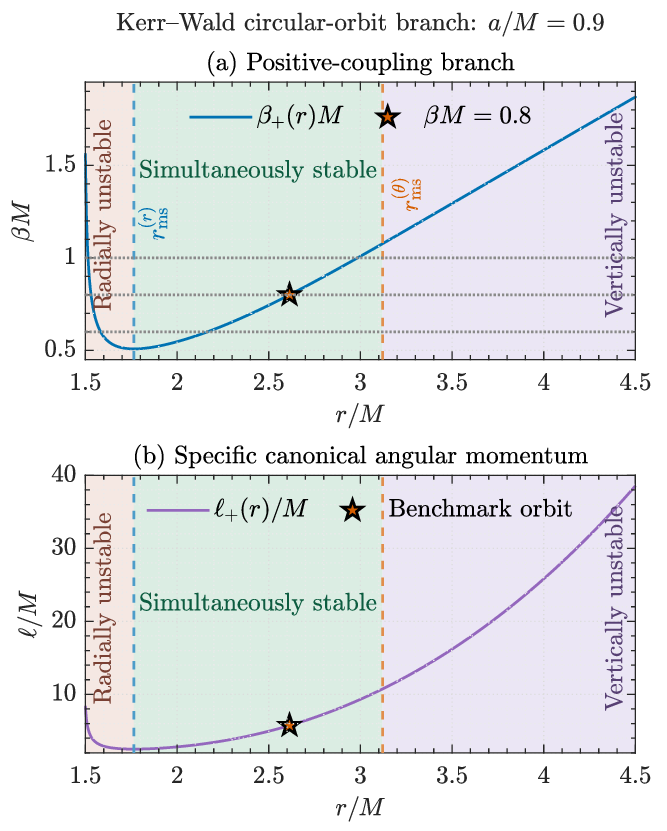}
\caption{\fontsize{7.6}{8.6}\selectfont Positive-coupling circular-orbit branch for $M=1$ and $a/M=0.9$. Panel~(a) plots $\be_+(r)M$, obtained from Eq.~\eqref{eq:betabranch}, and panel~(b) plots the associated specific canonical angular momentum $\ell_+(r)/M$ from Eq.~\eqref{eq:ellbranch}, both as functions of $r/M$. In each panel, the shaded central segment is the interval $r_{\rm ms}^{(r)}<r<r_{\rm ms}^{(\theta)}$ bounded by the marginal radii in Eq.~\eqref{eq:marginal09}; the adjacent inner and outer regions fail the radial and vertical stability conditions, respectively. The horizontal dotted lines in panel~(a) indicate the fixed-coupling levels $\be M=0.6$, $0.8$, and $1.0$. The marker in both panels identifies the benchmark orbit $(r/M,\be M,\ell/M)=(2.6133374153,0.8,5.7362294786)$ in Eq.~\eqref{eq:benchmark-orbit}.}
\label{fig:branch}
\end{figure}

\begin{figure}[tbp]
\centering
\includegraphics[width=0.8\columnwidth]{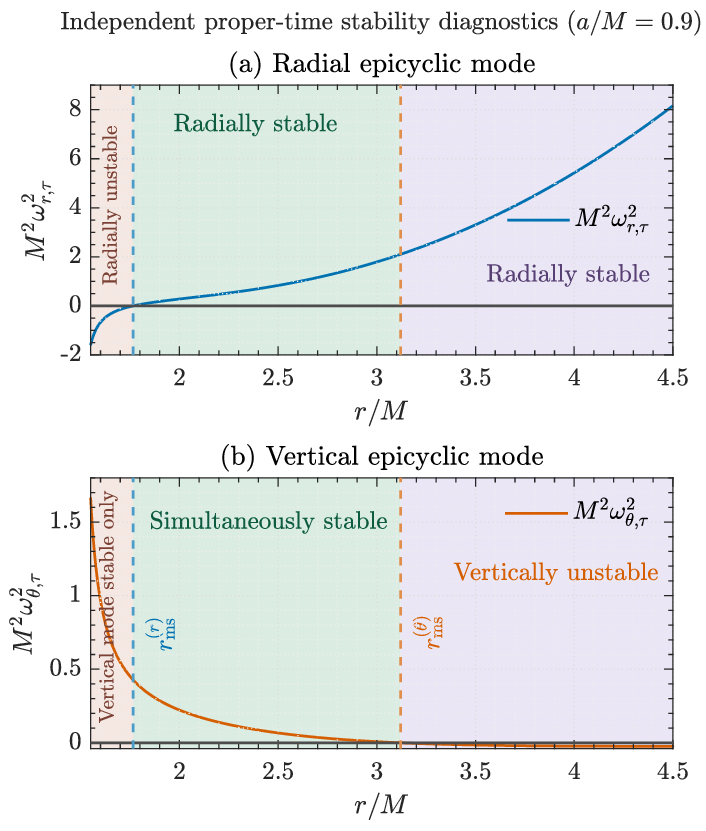}
\caption{\fontsize{7.6}{8.6}\selectfont Proper-time epicyclic-frequency squares along the positive-coupling branch for $M=1$ and $a/M=0.9$. Panel~(a) shows the radial frequency square $\omega_{r,\tau}^{2}$ calculated from the fixed-$(\be,\ell)$ radial derivative in Eq.~\eqref{eq:wr}; panel~(b) shows the independently obtained vertical frequency square $\omega_{\theta,\tau}^{2}$ from the off-equatorial Hamiltonian Hessian in Eq.~\eqref{eq:wthetaexplicit}. The radial curve vanishes at $r_{\rm ms}^{(r)}$, while the vertical curve vanishes at $r_{\rm ms}^{(\theta)}$, with the numerical values given in Eq.~\eqref{eq:marginal09}. The common positive-frequency-square interval is therefore precisely $r_{\rm ms}^{(r)}<r<r_{\rm ms}^{(\theta)}$. The shaded regions distinguish the inner radially unstable domain, the simultaneous-stability interval, and the outer vertically unstable domain.}
\label{fig:stability}
\end{figure}

The radius-parametrized solution is displayed in Fig.~\ref{fig:branch}: panel~(a) shows the positive-coupling branch $\be_+(r)M$ and panel~(b) shows the corresponding specific canonical angular momentum $\ell_+(r)/M$. The common stable segment is shaded in both panels, and the marked point identifies the benchmark orbit in Eq.~\eqref{eq:benchmark-orbit}. The independent stability diagnostics are shown in Fig.~\ref{fig:stability}: panel~(a) gives $\omega_{r,\tau}^2$ and panel~(b) gives $\omega_{\theta,\tau}^2$ along the same branch. Their zero crossings reproduce the two marginal radii in Eq.~\eqref{eq:marginal09}.

\section{Spin dependence and dynamical validation}\label{sec:spin-validation}

To determine how the stable segment changes with rotation, we solve the original circularity system, Eq.~\eqref{eq:circular}, at fixed radius while varying the dimensionless spin. For each spin, the nonlinear solve is initialized at the benchmark solution near $r/M=2.613337$ and continued inward and outward by using the preceding converged solution as the next initial guess. The radial and vertical marginal radii are then found independently by bracketed root searches applied to Eqs.~\eqref{eq:wr} and \eqref{eq:wthetaexplicit}. At every sampled solution we check the residuals of both original circularity equations and impose future-directed motion, $u^t>0$. We also verify that $\be(r)$ increases monotonically along each sampled stable segment. The resulting marginal radii and endpoint couplings are collected in Table~\ref{tab:spin}; the outer horizon is listed separately to make the exterior character of the stable intervals explicit.

\begin{table}[tbp]
\centering
\caption{\fontsize{7.6}{8.6}\selectfont Spin dependence of the simultaneously stable segment on the positive-coupling branch. The inner endpoint is radially marginal and the outer endpoint is vertically marginal. The radii are normalized by the black-hole mass $M$, and the coupling columns give the dimensionless products $\be_{\min}M$ and $\be_{\max}M$.}
\label{tab:spin}
\setlength{\tabcolsep}{2.0pt}
\renewcommand{\arraystretch}{1.0}
\begin{tabular}{@{}c c c c c c@{}}
\hline
$a/M$ & $r_+/M$ & \shortstack{$r_{\rm ms}^{(r)}$\\$/M$} & \shortstack{$r_{\rm ms}^{(\theta)}$\\$/M$} & $\be_{\min}M$ & $\be_{\max}M$\\
\hline
0.10 & 1.99499 & 2.13457 & 3.00002 & 3.28576 & 8.66674\\
0.20 & 1.97980 & 2.17860 & 3.00027 & 2.01273 & 4.34353\\
0.30 & 1.95394 & 2.19332 & 3.00137 & 1.48897 & 2.90797\\
0.40 & 1.91652 & 2.18664 & 3.00440 & 1.18714 & 2.19547\\
0.50 & 1.86603 & 2.16056 & 3.01096 & 0.98361 & 1.77355\\
0.70 & 1.71414 & 2.04303 & 3.04372 & 0.71145 & 1.30873\\
0.90 & 1.43589 & 1.76489 & 3.12060 & 0.50775 & 1.07654\\
0.99 & 1.14107 & 1.36575 & 3.17440 & 0.37928 & 1.01220\\
\hline
\end{tabular}
\end{table}

The data in Table~\ref{tab:spin} show two systematic trends over the sampled spins. The outer vertical marginal radius increases with spin, while the inner radial marginal radius varies only moderately at lower spin before moving inward more rapidly in the rapidly rotating regime. Both endpoint values of the dimensionless coupling decrease as the spin increases. The nonrotating limit is singular for this energy selection: at $a=0$ the normalized Wald potential has $A_t=0$, and a future-directed timelike orbit outside the Schwarzschild horizon has $E=-m u_t>0$. Hence no exterior timelike orbit can satisfy $\Einf=0$ at exactly zero spin. The increasing coupling required at low spin is consistent with the disappearance of the selected branch in that limit. Thus the stable branch is not characterized by a spin-independent interval of particle--field coupling. The continuation also confirms a positive $\dd\be/\dd r$ on the stable segment for each sampled spin, so each coupling strictly between the two endpoint values selects one stable-branch orbit. This uniqueness statement is restricted to the stable segment and does not exclude additional circular solutions outside it.

For each of the eight spin values considered in Table~\ref{tab:spin}, the selected physical branch has a single open interval in which both radial and vertical perturbations are stable. The computed intervals satisfy
\begin{equation}
r_{\rm ms}^{(r)}<5M/2<r_{\rm ms}^{(\theta)}.
\end{equation}
At $r=5M/2$, the required coupling and angular momentum depend on the spin. The asymptotic expressions below describe the limiting regimes $j\to0^+$ and $j\to1^-$; the intermediate-spin results are established by the numerical continuation summarized in Table~\ref{tab:spin}.

Write $j=a/M$, $x_r=r_{\rm ms}^{(r)}/M$, and $x_\theta=r_{\rm ms}^{(\theta)}/M$. At slow rotation the boundaries approach the equatorial static limit and $3M$, respectively,
\begin{align}
x_r&=2+2^{-1/3}j^{2/3}+O(j^{4/3}),\\
x_\theta&=3+\tfrac{40}{243}j^4+O(j^6).
\end{align}
The different powers account for the initial outward displacement of the inner boundary while the outer radius stays close to $3M$ in the first rows of Table~\ref{tab:spin}. Near extremality, with $\delta=1-j^2$, the inner boundary approaches the horizon radius in the limit, while the outer radius remains finite:
\begin{align}
x_r&=1+(2\delta)^{1/3}+O(\delta^{2/3}),\\
x_\theta&=\rho_* - c_*\,\delta+O(\delta^2),
\end{align}
where $\rho_*\simeq3.18116821$ and $c_*\simeq0.34244639$.

\begin{figure}[tbp]
\centering
\includegraphics[width=0.8\columnwidth]{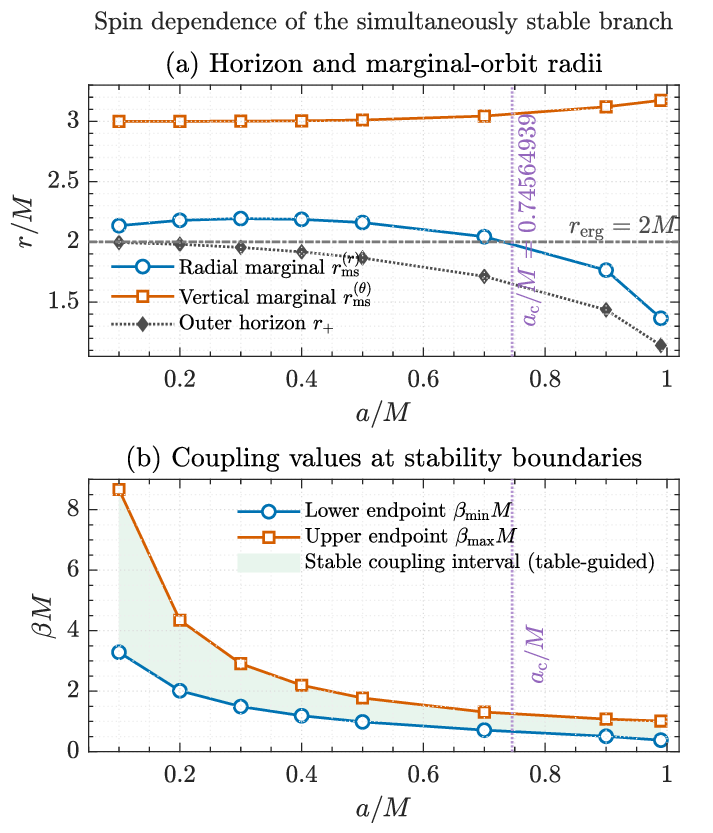}
\caption{\fontsize{7.6}{8.6}\selectfont Spin dependence of the marginal radii and endpoint couplings on the positive-coupling branch. Panel~(a) shows the outer-horizon radius $r_+/M$, the radial marginal radius $r_{\rm ms}^{(r)}/M$, and the vertical marginal radius $r_{\rm ms}^{(\theta)}/M$; the horizontal reference line marks the equatorial static limit $r=2M$. Panel~(b) shows the lower and upper coupling endpoints, $\be_{\min}M$ and $\be_{\max}M$, respectively; the shaded band is a table-guided visual envelope. In both panels, markers represent only the eight spin values in Table~\ref{tab:spin}, and connecting lines are visual guides rather than additional computed samples. The vertical dotted line marks $a_{\rm c}/M=0.74564939$, given analytically in Eq.~\eqref{eq:criticalspin}, where the inner radial marginal orbit crosses the equatorial static limit.}
\label{fig:spin}
\end{figure}

The location of the stable interval relative to the ergoregion provides a further geometric diagnostic. For the Kerr metric in Boyer--Lindquist coordinates, the static limit is determined by $g_{tt}=0$; at the equator it is $r_{\rm erg}=2M$ \cite{Kerr1963} and \cite{BoyerLindquist1967}. The stable segment lies wholly outside this surface at the lower sampled spins, whereas its inner radial marginal point lies inside it at sufficiently high spin. The transition is determined without interpolation by solving the three equations $\Rcal(2)=\Rcal'(2)=\Rcal''(2)=0$ for $(\be M,\ell/M,a/M)$. We obtain
\begin{equation}
\begin{aligned}
\frac{a_{\rm c}}{M}&=\sqrt{\frac{44-16\sqrt{7}}{3}}\simeq 0.74564939,\\
\be_{\rm c}M&=0.66255735,\qquad
\frac{\ell_{\rm c}}{M}=3.58906967.
\end{aligned}
\label{eq:criticalspin}
\end{equation}
At this point $M^2\omega_{\theta,\tau}^2=0.36610658>0$, confirming that the crossing is controlled by the radial marginal condition while the vertical mode remains stable. The stable interval therefore extends into the equatorial ergoregion precisely when $a_{\rm c}<a<M$. This geometrical result identifies the spin range in which simultaneously stable circular motion is available inside the equatorial ergoregion. Energy extraction involves additional dynamical processes, including the particle-process mechanism discussed by Bekenstein \cite{Bekenstein1973} and the electromagnetic mechanism of Blandford and Znajek \cite{BlandfordZnajek1977}; recent analyses of Kerr energy and angular-momentum transfer provide further context \cite{RuedaRuffini2023}.

The spin dependence is summarized in Fig.~\ref{fig:spin}. Panel~(a) compares the outer-horizon radius with the radial and vertical marginal radii at the eight sampled spins, while panel~(b) displays the corresponding lower and upper coupling endpoints.

The algebraic stability conditions can be tested independently by evolving perturbed trajectories. We therefore integrate the reduced Hamilton equations generated by Eq.~\eqref{eq:H} near the stable benchmark orbit with $a/M=0.9$ and $\be M=0.8$. The analytical proper-time frequencies are
\begin{equation}
M\omega_{r,\tau}=1.00418222,\qquad
M\omega_{\theta,\tau}=0.22050566.
\label{eq:benchmark-frequencies}
\end{equation}
Small radial and vertical displacements of amplitude $10^{-5}M$ were evolved with an adaptive Runge--Kutta integrator. Frequencies extracted from successive zero crossings were $1.00417426/M$ and $0.22050520/M$, respectively. The relative differences are below $8\times10^{-6}$. The corresponding coordinate-time frequencies, obtained from $\Omega_i=\omega_{i,\tau}/u^t$, are $M\Omega_r=0.542278$ and $M\Omega_\theta=0.119077$; the orbital frequency is $M\Omega_\phi=0.091272$. The initial Hamiltonian constraint differs from $-1/2$ only at quadratic order in the perturbation amplitude (below $2.4\times10^{-10}$), as expected for a linear epicyclic test. This verifies the two independent frequency expressions against direct integration of the full reduced Hamiltonian near the benchmark orbit.

\section{Discussion and conclusions}\label{sec:conclusions}

This work develops a detailed characterization of equatorial circular orbits of a charged massive test particle in the Kerr--Wald field on the energy level selected by vanishing asymptotically normalized canonical Killing energy. The condition is expressed in the residual-gauge-invariant form $\Einf=0$, Eq.~\eqref{eq:Einf}; in the gauge used for the explicit potential, where $A_t(\infty)=0$, it is equivalent to $E=0$. Because the canonical energy changes under a stationary constant shift of the electromagnetic potential, the normalized combination in Eq.~\eqref{eq:Einf} provides the appropriate gauge-independent specification of the selected energy level.

The construction begins with the exact equatorial mass-shell first integral, Eq.~\eqref{eq:radial}, and the two circularity conditions in Eq.~\eqref{eq:circular}. For the benchmark $M=1$ and $a/M=0.9$, their elimination yields the positive-coupling branch $\be_+(r)$ and its associated specific angular momentum $\ell_+(r)$, given in Eqs.~\eqref{eq:betabranch} and \eqref{eq:ellbranch}. Substitution into the original circularity equations verifies the branch independently of the resultant equation. The radial perturbation frequency follows from the second radial derivative in Eq.~\eqref{eq:wr}. The vertical frequency is obtained separately from the Hessian of the complete off-equatorial Hamiltonian, Eqs.~\eqref{eq:H} and \eqref{eq:wthetaexplicit}. Since the mixed radial--vertical Hessian vanishes on the equatorial plane, the two linear modes decouple there, and simultaneous stability is determined by the two positivity conditions stated after Eq.~\eqref{eq:Ntheta}.

For $a/M=0.9$, the radial and vertical marginal conditions give the distinct radii in Eq.~\eqref{eq:marginal09}. They bound a finite interval of circular solutions that is linearly stable against both radial and vertical perturbations. Figure~\ref{fig:branch} displays the algebraic branch and this common stable interval, while Fig.~\ref{fig:stability} shows the two independent frequency squares whose zero crossings determine its endpoints. Along this segment, the coupling increases from $\be M=0.5077453856$ to $\be M=1.0765392921$. A fixed particle in a fixed magnetic field has a fixed value of $\be$; its circular orbit is selected by intersecting the branch with the corresponding constant-coupling level. The benchmark $\be M=0.8$ gives the orbit and angular momentum quoted in Eq.~\eqref{eq:benchmark-orbit}, with the proper-time frequencies tested directly by Hamiltonian evolution in Eq.~\eqref{eq:benchmark-frequencies}.

The continuation in spin shows that the stable interval changes systematically across the sampled Kerr family. Table~\ref{tab:spin} lists the horizon radius, both marginal radii, and the endpoint couplings for all eight spin values. Figure~\ref{fig:spin} presents the tabulated values at the eight sampled spins, with connecting lines serving as visual guides between the computed data points. The inner radial marginal orbit moves inward as the spin approaches the rapidly rotating regime, while the outer vertical marginal orbit moves outward; both endpoint coupling values decrease over the tabulated range. The stable interval remains outside the horizon for every spin listed in Table~\ref{tab:spin}. Its inner endpoint reaches the equatorial static limit at the critical parameters in Eq.~\eqref{eq:criticalspin}. At that point the vertical frequency square remains positive, and the crossing is therefore controlled by radial marginality. The resulting ergoregion location provides a geometric condition relevant to studies of energy and angular-momentum transfer.

The analytical stability frequencies also pass an independent dynamical check. For the representative orbit at $a/M=0.9$ and $\be M=0.8$, the frequencies obtained from the linearized equations agree with those extracted from direct integration of the reduced Hamilton equations to relative differences below $8\times10^{-6}$. This comparison tests both perturbation sectors using the same Hamiltonian that defines the off-equatorial dynamics. It supports the consistency of the radial first-integral calculation and the independent vertical-Hessian calculation at the benchmark orbit.

The model treats the electromagnetic field as a test field on a fixed Kerr spacetime and the charged particle as a test body. Its dynamical description therefore isolates the Lorentz-force motion; electromagnetic backreaction on the geometry, the particle self-force, radiation reaction, and collective plasma effects lie beyond the present test-field and test-particle approximation. The resultant construction in Appendix~\ref{app:domain} supplies algebraic equations for the two marginal boundaries. The single-interval structure and coupling monotonicity are established numerically for the eight spins listed in Table~\ref{tab:spin}. These results provide a systematic set of benchmark solutions for extending the continuation across the full subextremal spin range and for investigating additional admissible branches.

Within these assumptions, the principal result is a spin-dependent, finite interval of equatorial circular orbits satisfying $\Einf=0$ and stable against both independent linear perturbation modes. Accordingly, the exact branch construction, the independent radial and vertical stability analyses, the spin-dependent marginal boundaries, and the Hamiltonian frequency validation establish a coherent characterization of stable charged-particle circular motion in the Kerr-Wald field.

\appendix
\section{Algebraic determination of the stable interval}\label{app:domain}
Set $M=1$, $s=a^2$, $w=X/\be$ and $z=\be^2$. In terms of $D=4s(r-w)+(2-r)w^2$, Eq.~\eqref{eq:radial} at circularity gives $z=r\Delta/D$. Substituting $X=\be w$ and $\be^2=r\Delta/D$ into Eq.~\eqref{eq:Rprime} gives $C=c_2w^2+c_1w+c_0=0$, where
\begin{align}
c_2&=r(r-2)^2-s,\nonumber\\
c_1&=2\big[s^2+sr(r^2+r-4)+r^3(r-2)^2\big],\nonumber\\
c_0&=4sr^2(1+s-3r+r^2).
\end{align}
With these coefficient signs, $C_{,w}>0$ selects the root through the critical orbit. In the exterior ($r>1$, $\Delta>0$), we require $D>0$, take $\be=+\sqrt{r\Delta/D}$, and recover $\ell=\be(w+r^2+s)$. Future-directed motion requires $w<r^2+s$, since $u^t/\be=2a(r^2+s-w)/(r\Delta)$.

For use with polynomial inequalities, define $F_r=Dr^4\omega_{r,\tau}^2$ and $F_\theta=r^5\Delta\omega_{\theta,\tau}^2/z$ after the above substitution in Eqs.~\eqref{eq:wr} and \eqref{eq:wthetaexplicit}. Since $D>0$, $r>r_+$, and $z>0$ on the selected exterior branch, these multipliers preserve the signs of the corresponding squared frequencies. Direct substitution gives the following polynomial representatives:
\begin{align}
F_r={}&4r^7-16r^6+4r^5s-10r^5w+16r^5
-20r^4s+32r^4w \nonumber\\
&-10r^3sw+44r^3s-5r^3w^2-24r^3w
-12r^2s^2-12r^2sw \nonumber\\
&-16r^2s+16r^2w^2+24rsw-12rw^2
-4s^2w+2sw^2,\\
F_\theta={}&2r^5w+4r^4s-4r^4w+2r^3sw-8r^3s
+r^3w^2 \nonumber\\
&+4r^2s^2-2r^2w^2+4rs^2-4s^2w+2sw^2.
\end{align}
These expressions follow directly from the fixed-$(\beta,\ell)$ radial derivative and the off-equatorial Hamiltonian Hessian; they introduce no additional approximation. The physical endpoint candidates are obtained by solving $C=0$ together with $F_r=0$ or $F_\theta=0$, while retaining $C_{,w}>0$, $D>0$, $r>r_+$, and the future-directed condition. The numerical continuation reported in Table~\ref{tab:spin} selects the physical roots and verifies one common open stability interval for each of the eight listed spins. The endpoint asymptotics are derived from the corresponding resultant polynomials below.

The endpoint polynomials can be reconstructed without choosing a radical representation of $w$:
\begin{align}
P_r&=\frac{\operatorname{Res}_w(C,F_r)}{16r^4\Delta^2},\\
P_\theta&=-\frac{\operatorname{Res}_w(C,F_\theta)}
 {16r^2s^2(2r-1)\Delta^2}.
\end{align}
Their degrees in $r$ are 12 and 6, respectively. With the physical endpoint conditions above, $P_r(2,s)=3s^2(3s^2-88s+48)$ yields Eq.~\eqref{eq:criticalspin}. The inner endpoint lies above $2$ for $0<a<a_{\rm c}$ and below $2$ for $a_{\rm c}<a<1$.

At $s\to0^+$, substituting $r=2+ks^{1/3}$ in $P_r$ and $r=3+ks^2$ in $P_\theta$ gives $(2k^3-1)(2k^3-9)=0$ and $243k-40=0$, respectively, at leading order. The lower endpoint in the small-spin domain is the first real radial root. Of the two roots emerging above $r=2$, this selects $k^3=1/2$. At $s\to1^-$, the substitution $r=1+k(1-s)^{1/3}$ gives $k^3=2$ for the inner endpoint. These rescaled leading equations have simple physical roots, giving the orders of the remainders quoted in Sec.~\ref{sec:spin-validation}. The outer limiting radius $\rho_*$ is the root of $P_\theta(r,1)=0$ above $5/2$. It is simple, so implicit differentiation gives $c_*=-\partial_sP_\theta/\partial_rP_\theta$ evaluated at $(r,s)=(\rho_*,1)$.

\end{document}